 \documentclass[final,3p,times]{elsarticle}
\usepackage{amssymb}
\usepackage{amsmath}
\usepackage{graphicx}
\usepackage{hyperref}
\usepackage{xcolor}

\journal{Acta Astronautica}

\begin{document}

\begin{frontmatter}



\title{Contactability and Connectivity in Galactic Civilization Networks: \\ A Network-Theoretic Framework for SETI}


\author[FRIS,TCU]{Kohji Tsumura\corref{cor1}} %% Author name
\cortext[cor1]{Corresponding author}
\ead{tsumura@astr.tohoku.ac.jp}

\affiliation[FRIS]{organization={Frontier Research Institute for Interdisciplinary Sciences, Tohoku University},%Department and Organization
            addressline={6-3, Aramaki aza Aoba}, 
            city={Sendai},
            postcode={980-8578}, 
            state={Miyagi},
            country={Japan}}
            
\affiliation[TCU]{organization={Department of Natural Science, Faculty of Science and Engineering, Tokyo City University},%Department and Organization
            addressline={1-28-1 Tamazutsumi}, 
            city={Setagaya},
            postcode={158-8557}, 
            state={Tokyo},
            country={Japan}}
            
%% Abstract
\begin{abstract}
The probability of interstellar contact depends not only on the number of technological civilizations in the Galaxy but also on their ability to form communication networks. 
We investigate this problem using a network-theoretic approach in which civilizations are modeled as nodes randomly distributed within a Galactic disk 
and communication links are established whenever their separation is smaller than a characteristic communication distance. 
Monte Carlo simulations show that the network properties are governed by a single dimensionless parameter, $\eta = N(cL/R)^2$,
where \(N\) is the number of civilizations, \(L\) is the communicative lifetime, \(c\) is the speed of light, and \(R\) is the Galactic radius. 
The probability of isolation follows \(P_0 \simeq e^{-\eta}\), and two characteristic thresholds are identified: 
a contact threshold at \(\eta_{\rm contact}\simeq1\) and a network threshold at \(\eta_{\rm network}\simeq4.33\), corresponding to the emergence of a giant connected component. 
These thresholds divide Galactic civilization networks into three connectivity regimes: the Isolation, Contact, and Network Phases. 
We further show that the framework can be combined with the Drake equation to derive quantitative conditions for interstellar contact. 
The results provide a network-theoretic framework for SETI and indicate that the absence of contact does not by itself require civilizations to be rare: 
insufficient Galactic connectivity, governed not by abundance alone but by the contactability parameter $\eta$, offers one possible interpretation of the Fermi paradox.

\end{abstract}

\begin{graphicalabstract}
\includegraphics[width=\linewidth]{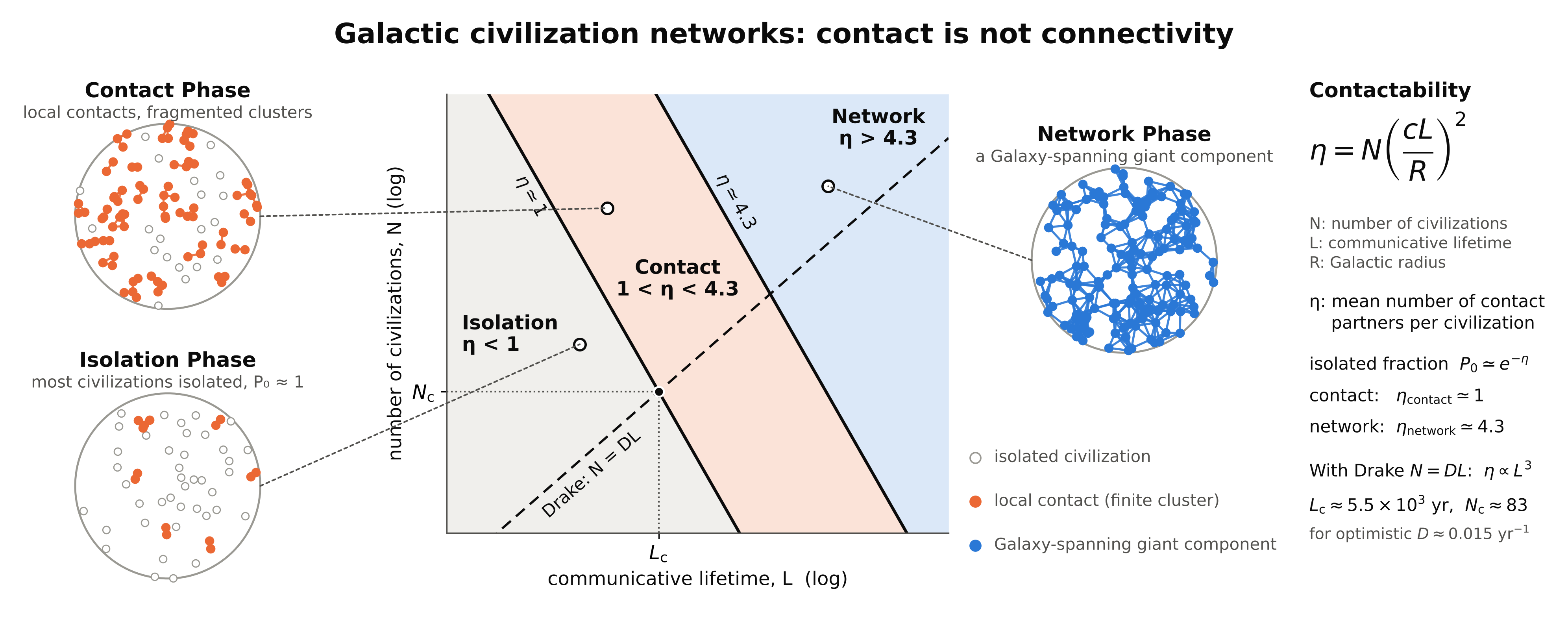}
\end{graphicalabstract}

\begin{highlights}
\item Interstellar contact is modeled as a random geometric network of civilizations
\item Network connectivity is governed by one parameter, contactability $\eta = N(cL/R)^2$
\item Contact becomes typical at $\eta \simeq 1$, but a Galaxy-wide network emerges at $\eta \simeq 4.3$
\item Even optimistically, the Drake equation implies contact needs $\sim5000$-yr lifetimes
\item Silence need not imply rarity: civilizations may lie in an Isolation Phase
\end{highlights}

%% Keywords

\end{frontmatter}



\section{Introduction}
\subsection{The Fermi Paradox and the Problem of Interstellar Contact}
The apparent contradiction between the vast age and size of the Galaxy and the absence of convincing evidence for extraterrestrial intelligence is commonly known as the Fermi paradox. 
Since Fermi's famous question, ``Where is everybody?'', the paradox has remained one of the central problems in astrobiology and the search for extraterrestrial intelligence (SETI) \citep{Hart1975}.
SETI has developed into a broad scientific enterprise encompassing the search for technosignatures, interstellar communication, 
and the detection of evidence for extraterrestrial technological civilizations \citep{Tarter2001}.

Many proposed resolutions to the Fermi paradox focus on the abundance of technological civilizations. 
Such explanations typically invoke a low probability of abiogenesis, the rarity of intelligence, self-destruction of advanced civilizations, or limitations imposed by astrophysical environments. These arguments are often framed in terms of the expected number of civilizations in the Galaxy, as represented by the Drake equation \citep{Drake1965}.
However, the existence of many civilizations does not necessarily imply that interstellar contact is likely. 
Even if the Galaxy hosts a large number of technological societies, they may remain spatially isolated or temporally disconnected. 
A civilization can communicate only within a finite range and for a finite duration, 
implying that the probability of contact depends not only on the number of civilizations but also on their spatial distribution and communication capabilities.

This distinction highlights an often overlooked aspect of the Fermi paradox: the problem may not be one of abundance alone, but also of connectivity. 
From this perspective, the key question becomes not how many civilizations exist, 
but whether those civilizations can establish communication links that connect them into a larger Galactic network.
The possibility that advanced civilizations may become members of larger Galactic communication communities has been discussed since the early years of SETI \citep{Bracewell1960}. Nevertheless, most quantitative studies have focused on the abundance and detectability of civilizations rather than on the connectivity of the resulting communication network.

\subsection{Limitations of the Drake Equation} \label{sec:Drake}
The Drake equation has long served as the conceptual foundation of SETI. 
Originally introduced by \citet{Drake1965} to organize the key factors governing the abundance of communicative civilizations in the Galaxy, 
the equation estimates the expected number of detectable technological civilizations present in the Milky Way at a given time.

The Drake equation is conventionally written as
\begin{equation}
N = R_\star \cdot f_{p} \cdot n_{e} \cdot f_{l} \cdot f_{i} \cdot f_{c} \cdot L
\label{eq:drake}
\end{equation}
where $R_\star $ is the Galactic star formation rate, $f_{p}$ is the fraction of stars hosting planetary systems, $n_{e}$ is the number of potentially habitable planets per system, 
$f_{l}$ is the probability that life emerges, $f_{i}$ is the probability that intelligence evolves, $f_{c}$ is the fraction of intelligent civilizations that develop detectable communication technologies,
and $L$ is the mean duration of such communicative activity. 
The resulting quantity $N$ represents the number of civilizations simultaneously capable of communication within the Galaxy.

Over the past decades, major advances in exoplanet science have considerably improved our knowledge of several astrophysical factors in the Drake equation
($R_{\rm ASTRO}=R_\star  \cdot f_p \cdot n_e \sim 0.1$; \citet{Prantzos2020}).
However, large uncertainties remain in the biological and sociological terms ($f_{\rm BIOTEC}=f_l \cdot f_i \cdot f_c$), 
particularly those associated with the emergence, evolution, and longevity of technological civilizations.
Previous estimates of $f_{\rm BIOTEC}$ span an enormous range, from highly pessimistic values approaching zero to optimistic values of order unity. 
For example, \citet{Tsumura2020} estimated $f_i \sim 0.15$ from the frequency distribution of mass extinction events on Earth.
Assuming the most optimistic case, $f_l=f_c=1$, this implies $f_{\rm BIOTEC}\sim0.15$.
At the opposite extreme, \citet{Totani2020} argued that the probability of generating a life form with advanced genetic information through purely random, abiotic chemical reactions may be as low as $f_l \sim 10^{-40}$, leading to an extremely small value of $f_{\rm BIOTEC}$.
Consequently, estimates of the expected number of communicative civilizations, $N$, continue to span many orders of magnitude.

Recent efforts to constrain the abundance of communicative civilizations using modern astrophysical data have nevertheless produced a wide range of estimates. 
For example, \citet{Westby2020} derived expected numbers of communicating civilizations under a set of astrobiological Copernican assumptions
and emphasized that large separations between civilizations may render interstellar communication extremely difficult.
This uncertainty in $N$ is one of the main motivations for seeking a framework that depends not only on the abundance of civilizations but also on their ability to establish contact.

Several authors have pointed out that the practical implications of the Drake equation cannot be inferred from civilization abundance alone.
Early attempts to relate the abundance and longevity of technological civilizations to the prospects for interstellar communication were made by \citet{vonHoerner1961}, 
who emphasized the role of civilization lifetime in determining the separation between neighboring civilizations. 
Recent work has also reformulated the Drake framework to address alternative questions, 
such as the total number of technological species that have ever arisen in cosmic history rather than the number currently existing \citep{Frank2016}.
More recently, \citet{Prantzos2020} highlighted the importance of the communicative lifetime \(L\) 
and argued that the probability of interstellar contact depends on the extent of the Galactic volume influenced by technological civilizations.
Recent studies have also examined the statistical properties of first contact. 
\citet{Kipping2020} showed that contact events are expected to be biased toward older civilizations because long-lived technological species are more likely to be detected.
These studies show that civilization abundance alone is insufficient for assessing the prospects for interstellar contact. 
However, such studies treat contact as a pairwise phenomenon and do not address whether civilizations form a connected Galactic-scale communication network.
This highlights the need to consider not only how many civilizations exist, but also whether they can establish communication links that produce large-scale connectivity.

More fundamentally, the Drake equation addresses civilization abundance rather than mutual accessibility. 
Civilizations may remain effectively isolated because of large spatial separations or limited communication ranges, even when many coexist within the Galaxy. 
This distinction is particularly relevant to the Fermi paradox, suggesting that the absence of contact may reflect limited Galactic connectivity rather than civilization scarcity.

To address this issue, it is necessary to move beyond population estimates and consider the connectivity of Galactic civilizations.
Such a perspective requires an explicit description of the communication relationships among civilizations.
The distinction between civilization abundance and communication accessibility has been recognized previously. 
\citet{Hetesi2006} argued that the Drake equation does not directly estimate the number of civilizations 
with which communication is actually possible and emphasized the importance of finite communication distances. 
However, their treatment remained qualitative and did not address the global connectivity of Galactic communication networks.

\subsection{Network Perspectives on Galactic Civilizations}\label{sec:netpers}
Network science provides a natural framework for studying the problem of interstellar contact. 
In this approach, civilizations are represented as nodes in a network, while communication opportunities between civilizations are represented as links. 
The existence of interstellar contact can then be understood as a question of network connectivity rather than merely a question of civilization abundance.

Previous studies have recognized the importance of spatial separation in determining the prospects for interstellar communication.
For example, \citet{Oliver1975} showed that the expected number of nearby civilizations depends strongly on civilization longevity, thereby emphasizing the importance of local communication opportunities.
More recently, studies using contemporary astrophysical constraints have estimated the abundance and spatial separation of communicative civilizations in the Galaxy \citep{Westby2020}.
Several studies have examined contact and detection from statistical and geometrical perspectives. 
\citet{Balbi2018} emphasized the role of temporal structure and causal contact in SETI, 
while \citet{GrimaldiMarcy2018} developed a Bayesian framework for estimating the number of artificial signals crossing the Earth. 
\citet{Grimaldi2018} showed that detectable signals may originate from civilizations that no longer exist. 
Together, these studies demonstrate the importance of spacetime structure, 
but they do not address whether communication links among many civilizations form a connected Galactic-scale network.
However, these approaches focus primarily on civilization counts, characteristic distances, or pairwise interactions rather than on the global connectivity of civilization networks. 

Network-based approaches have been widely used to investigate the structure and dynamics of complex systems, 
including social interactions, technological infrastructures, biological systems, and transportation networks \citep{Newman2018}. 
One of the central questions in network science concerns the emergence of large-scale connectivity from local interactions. 
Such phenomena are often described in terms of percolation theory, which studies the formation of connected clusters as links are progressively added to a network \citep{StaufferAharony1992}.
The problem of interstellar communication is fundamentally spatial.
Civilizations occupy positions in physical space and communication is possible only over finite distances. 
Consequently, the corresponding communication network is naturally represented by a random geometric graph (RGG), 
in which nodes are distributed in space and two nodes are connected whenever their separation is smaller than a specified interaction distance \citep{Penrose2003}. 
RGGs provide a simple yet powerful framework for studying connectivity in spatially embedded systems and have been applied in a variety of contexts, 
including wireless communication networks, ecological systems, and distributed sensor networks.
A key property of RGGs is the existence of a percolation transition. 
In continuum percolation models, randomly distributed nodes form connected clusters whose sizes increase with node density or interaction range, 
eventually generating a giant connected component that spans the system \citep{MeesterRoy1996,StaufferAharony1992}.

These concepts suggest that the question posed by the Fermi paradox may be reformulated in terms of network formation. Instead of asking only how many civilizations exist in the Galaxy, 
one may ask whether the communication links among those civilizations are sufficient to produce large-scale connectivity. 
This perspective motivates the application of network science and percolation theory to Galactic civilization networks and forms the basis of what we refer to as Galactic Civilization Network Theory (GCNT).

Related ideas have also been explored in the context of interstellar colonization.
Using percolation theory, \citet{Landis1998} showed that local expansion processes can produce disconnected clusters rather than a Galaxy-wide civilization, 
highlighting the importance of connectivity thresholds in large-scale Galactic structures.
Whereas that work concerns the expansion of a colonizing civilization,
we consider whether independently emerging technological civilizations form a connected Galactic-scale communication network. 
GCNT thus shifts the focus from individual contacts and detections to large-scale communication connectivity, 
and so addresses a different aspect of the Fermi paradox.

\subsection{Objectives of This Study}
The objective of this study is to investigate the statistical conditions required for interstellar contact among Galactic civilizations.
To this end, we model Galactic civilizations as a spatially embedded communication network in which civilizations are represented as nodes 
and communication links are established when their separation is smaller than a characteristic communication distance.
Our goal is to identify the governing parameter that controls communication connectivity among Galactic civilizations 
and to determine the conditions under which civilizations remain isolated, establish interstellar contact, or become members of large-scale communication networks.
In this way, the present study provides a first quantitative realization of GCNT.

The present paper (Paper~I) is the first of a four-paper series on GCNT,
and develops the basic framework under the simplifying assumption of spatial and temporal uniformity. 
Paper~II \citep{GCNT2} introduces Galactic structure and Galactic Habitable Zone (GHZ) models. 
Paper~III \citep{GCNT3} introduces explicit spacetime causality, separating the detection range from the light horizon and distinguishing between listening, audibility, mutual listening, and relay. 
Paper~IV \citep{GCNT4} generalizes the population itself by allowing civilizations to have different communicative lifetimes and detection ranges. 
Together, the four papers build progressively more realistic models of Galactic civilization networks.

%%% Section 2 %%%%%%%%%%%%%

\section{Model}
\subsection{Galactic Civilization Network Model}
\subsubsection{Galactic Civilizations}
We consider a population of technological civilizations distributed within the Galactic disk. 
The Galaxy is approximated as a circular disk of radius $ R = 50,000 \ {\rm ly}$, which is comparable to the radius of the Milky Way.
A total of \(N\) civilizations are placed randomly within the disk.
For simplicity, the spatial distribution of civilizations is assumed to be homogeneous, 
such that each civilization has an equal probability of occupying any location within the Galactic disk.

In the present study, all civilizations are assumed to coexist during the same epoch. 
In other words, civilizations are treated as if they emerged simultaneously and remained active throughout the duration of the simulation. 
This simplifying assumption allows us to isolate the role of spatial connectivity and communication range 
without introducing additional temporal effects associated with civilization birth and extinction.
Each realization of the model is generated by independently assigning the Cartesian coordinates of all civilizations within the disk.
Although the real Galaxy exhibits spiral structure and spatial density gradients, 
the present idealized model is sufficient for investigating the fundamental statistical properties of interstellar communication networks.
The present paper considers the simplest GCNT limit, with civilizations distributed uniformly in space and time. 
Paper~II relaxes spatial uniformity through Galactic structure and GHZ models, while Paper~III introduces temporal structure and explicit spacetime causality.

\subsubsection{Network Construction and Monte Carlo Simulations}\label{sec:MonteCarlo}
Each civilization is assumed to remain technologically active for a characteristic communicative lifetime $L$.
Communication signals propagate at the speed of light $c$, 
implying that a civilization can exchange information with another civilization only when their separation is smaller than the distance travelled by a signal during that lifetime, $cL$.
Accordingly, two civilizations $i$ and $j$, separated by a distance $d_{ij}$, are considered connected when $d_{ij} \le cL$.
Otherwise, no communication link is established.
The resulting system is represented as an undirected graph in which civilizations correspond to nodes and communication links correspond to edges.
A link is assigned between every pair of civilizations satisfying the communication criterion described above.

The topology of the resulting Galactic civilization network is controlled by three parameters: 
the Galactic radius \(R\), the number of civilizations \(N\), and the communicative lifetime \(L\). 
In the present study, \(R\) is fixed at 50,000 ly, while \(N\) and \(L\) are varied over a wide range in order to explore different network configurations.
For each \((N,L)\) pair, 100 independent Monte Carlo realizations are generated. 
The explored parameter space covers $2 \le N \le 10^4$ and $10^2\ {\rm yr} \le L \le 4\times10^4\ {\rm yr}$.
To resolve the low-$N$ regime in detail, all integer values were sampled for $2 \le N \le 40$. 
For larger $N$, logarithmically spaced values were used up to $N=10^4$. 
The communicative lifetime $L$ was sampled using logarithmically spaced intervals over the entire range considered.
Network properties reported throughout this paper represent ensemble averages over these realizations.

\subsection{Expected Number of Contacts} \label{sec.contact}
Under the assumption of a homogeneous spatial distribution, the mean surface density ($n$) of civilizations within the Galactic disk is
\begin{equation}
n = \frac{N}{\pi R^2}.
\end{equation}

For an arbitrary civilization, potential communication partners are located within a circular region of radius \(cL\), 
corresponding to the maximum communication distance defined in the previous section. 
The area of this communication region ($A$) is therefore
\begin{equation}
A = \pi (cL)^2.
\end{equation}

Assuming that civilizations are distributed independently and uniformly within the Galactic disk, 
the expected number of civilizations located inside the communication region ($\langle k \rangle$) is given by
\begin{equation}
\langle k \rangle = nA = \frac{N}{\pi R^2} \times \pi (cL)^2 = N\left(\frac{cL}{R}\right)^2.
\label{eq:k}
\end{equation}

The quantity $\langle k \rangle$ represents the expected number of direct communication partners of a civilization. 
In graph-theoretical terms, it corresponds to the mean degree of the Galactic civilization network.
For convenience, we define
\begin{equation}
\label{eq:eta}
\eta = N\left(\frac{cL}{R}\right)^2.
\end{equation}
The parameter $\eta$ corresponds to the expected number of direct contacts per civilization, $ \eta = \langle k \rangle $, in the limit \(cL/R\to0\).
Because \(\eta\) depends only on the total number of civilizations and their communication range relative to the Galactic size, 
it provides a compact description of the connectivity expected within the network.

Equations~\eqref{eq:k} and \eqref{eq:eta} assume that the communication region of every civilization lies entirely within the Galactic disk. 
Civilizations near the boundary have fewer potential neighbours, so Equation~\eqref{eq:k} overestimates the mean degree. 
The exact mean degree is $\langle k\rangle = (N-1)\,P(d\le cL)$, where $P(d\le cL)$ is the probability that two points drawn uniformly 
from the disk are separated by less than $cL$. For $cL/R\ll1$,
\begin{equation}
\label{eq:boundary}
P(d\le cL)=\left(\frac{cL}{R}\right)^{2}
\left[1-\frac{4}{3\pi}\frac{cL}{R}+\mathcal{O}\!\left(\frac{(cL)^{3}}{R^{3}}\right)\right],
\end{equation}
The contactability parameter $\eta$ therefore corresponds to the mean degree in the limit $cL/R\to0$. 
The correction is 4\% at $cL/R = 0.1$ and 8\% at $cL/R = 0.2$, but reaches 33\% at the largest communication distance sampled, $cL/R = 0.8$; 
it therefore matters only when the communication distance approaches the size of the Galactic disk.

In the following sections, we examine whether the network properties are primarily controlled by \(\eta\), 
despite being generated from two independent model parameters, \(N\) and \(L\).

%%% Section 3 %%%%%%%%%%%%%

\section{Results} \label{sec:result}
\subsection{Isolation Probability and the Contact Threshold}
\subsubsection{Phase Diagram of the Isolation Probability}
To investigate the conditions required for interstellar contact, we first examine the isolation probability, $P_0$,
defined as the fraction of civilizations having no communication links to any other civilization in a given network realization. 
By construction, \(P_0=1\) corresponds to a completely isolated population, whereas \(P_0=0\) indicates that every civilization possesses at least one communication partner.

\begin{figure}[htb]
\centering
\includegraphics[width=0.55\linewidth]{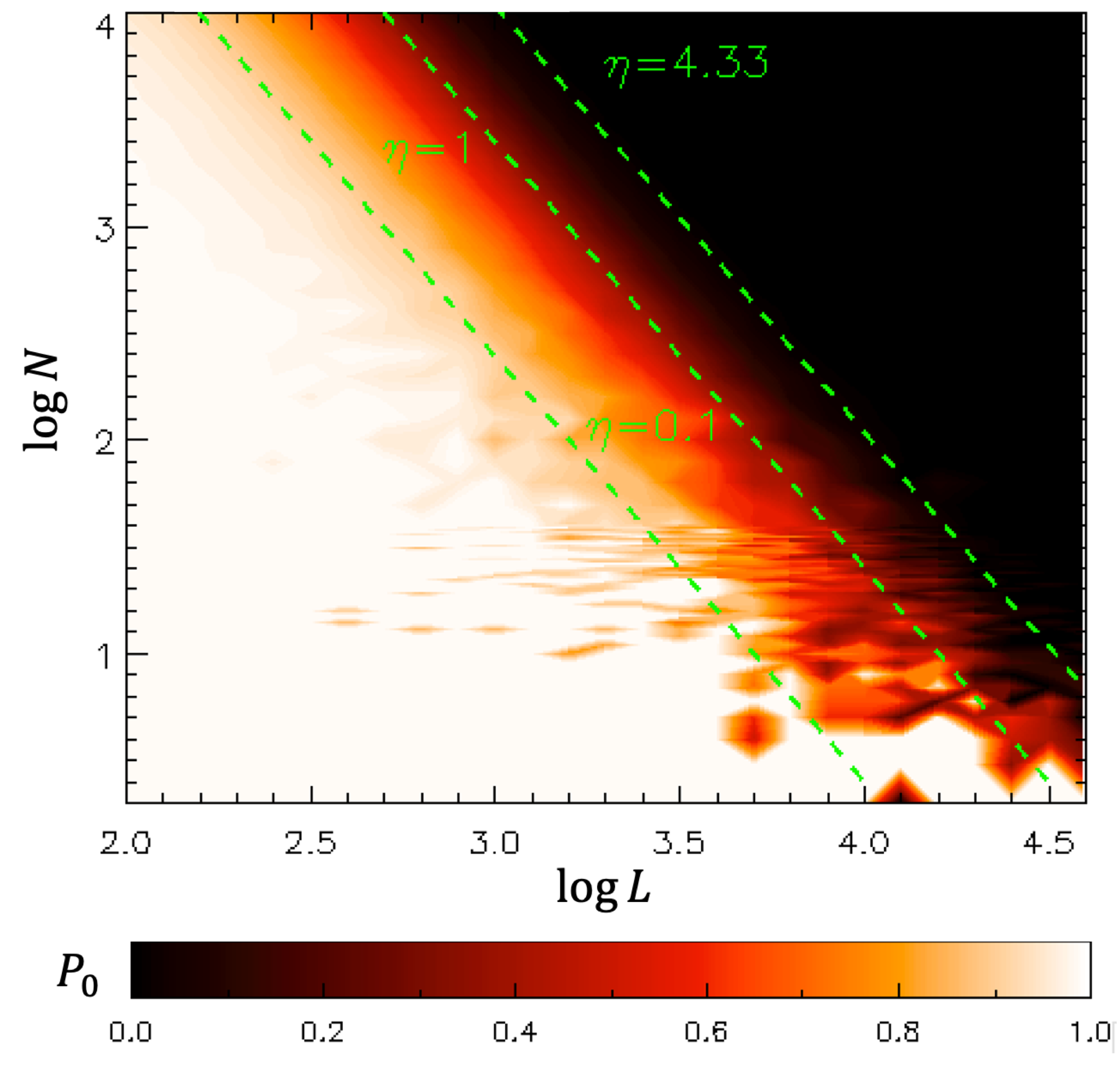}
\caption{
Phase diagram of the isolation probability $P_0$ in the $(N,L)$ parameter space. 
The colour scale represents $P_0$, the fraction of civilizations that remain isolated from all others. 
Three green dashed lines representing $\eta$ = 0.1, 1, and 4.33 are overplotted, 
where $\eta_{\rm contact} = 1$ and  $\eta_{\rm network} = 4.33$ are the contact and network thresholds, respectively.
Regions with small $N$ and short communicative lifetimes $L$ are dominated by isolated civilizations ($P_0 \simeq 1$), 
whereas increasing either quantity rapidly reduces the isolation probability. 
The transition separates a regime where interstellar contact is unlikely from one where contact becomes increasingly probable.
}
\label{fig:P0map}
\end{figure}

Figure~\ref{fig:P0map} shows the mean isolation probability in the (\(N,L\)) parameter space obtained from Monte Carlo simulations. 
A clear transition is visible between two distinct regimes. 
For small values of \(N\) and \(L\), the isolation probability remains close to unity, 
indicating that most civilizations are unable to establish direct communication with any neighbours. 
As either the number of civilizations or the communicative lifetime increases, the isolation probability decreases rapidly and eventually approaches zero.
The transition boundary appears approximately linear in logarithmic coordinates, 
suggesting that the isolation probability is controlled not by \(N\) or \(L\) independently, but by a particular combination of the two quantities. 
This behavior implies the existence of a characteristic scale governing the onset of interstellar contact.

From a SETI perspective, this transition separates a regime in which civilizations are predominantly isolated from a regime in which direct contact becomes increasingly probable. 
The existence of such a boundary suggests that the absence of observed extraterrestrial contact may not necessarily imply the absence of extraterrestrial civilizations, 
but could instead reflect the connectivity properties of Galactic civilization networks.

\subsubsection{Collapse onto a Universal Function of $\eta$} \label{sec:Poeta}
\begin{figure}[htb]
\centering
\includegraphics[width=0.6\linewidth]{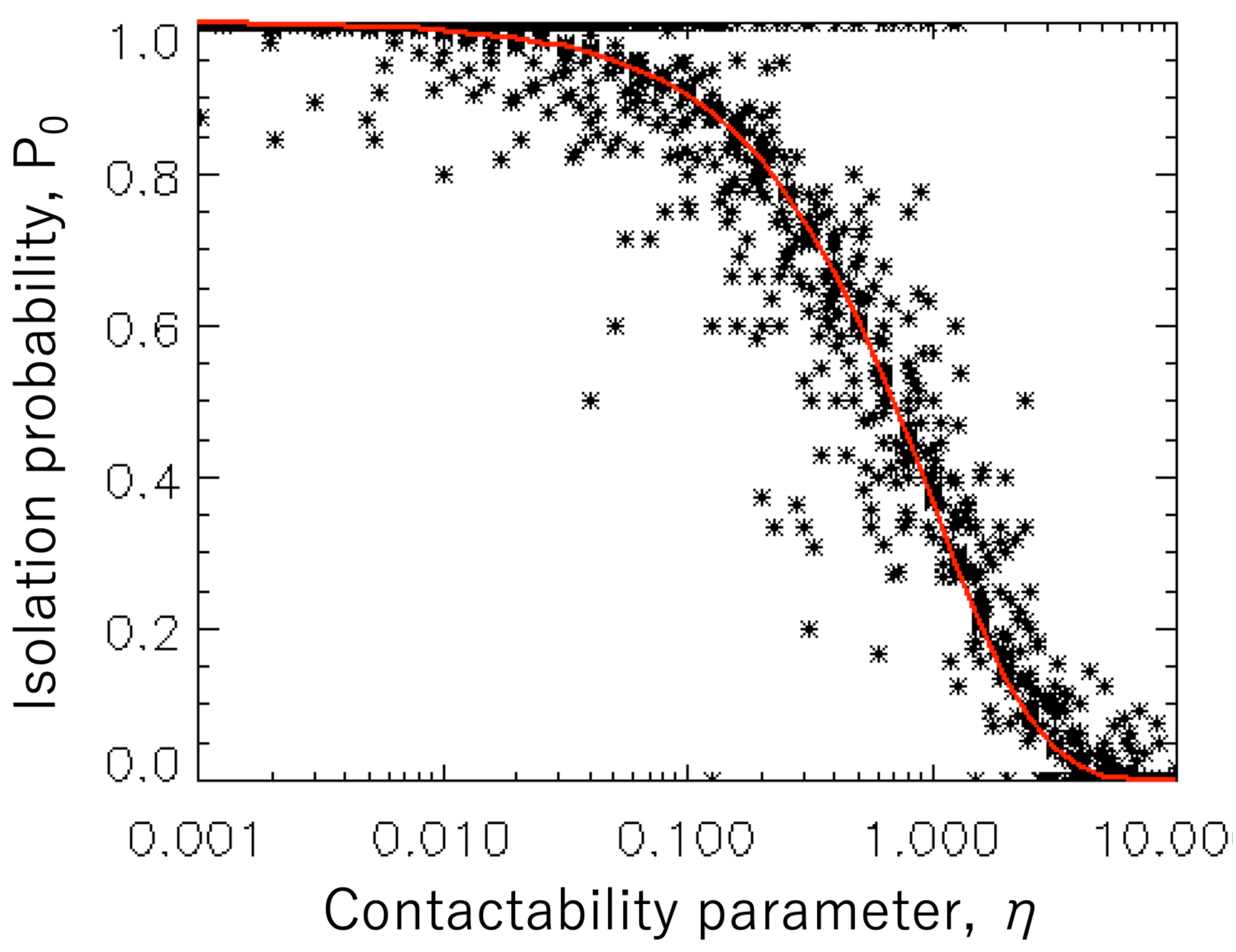}
\caption{
Isolation probability $P_0$ as a function of the contactability parameter, $\eta = N(cL/R)^2$, which is the expected number of direct contacts per civilization in the limit \(cL/R\to0\).
Symbols represent Monte Carlo simulations for different combinations of $N$ and $L$, while the red solid curve shows the Poisson prediction $P_0=e^{-\eta}$.
The collapse of all simulation results onto a single curve indicates that the isolation probability is governed by the expected number of contacts per civilization.
The departures from the curve at small $\eta$ reflect the boundary deficit discussed in Section~\ref{sec:Poeta}, since small $\eta$ is necessarily reached at large $cL/R$.
}
\label{fig:P0eta}
\end{figure}

The phase diagram shown in Figure~\ref{fig:P0map} suggests that the transition in the isolation probability is controlled by a specific combination of the model parameters \(N\) and \(L\). To investigate this possibility, the isolation probability is replotted as a function of the contactability parameter, \(\eta\), defined in equation~(\ref{eq:eta}).
Figure~\ref{fig:P0eta} shows the resulting relationship between \(P_0\) and \(\eta\). Remarkably, the simulation results are well described by
\begin{equation}
P_0 = e^{-\eta},
\label{eq.probability}
\end{equation}
shown by the red solid curve.
Despite being obtained from a wide range of civilization numbers and communication distances, all simulation results collapse onto this universal relation. 
This data collapse demonstrates that the isolation probability is determined primarily by the expected number of contacts per civilization rather than by \(N\) or \(L\) individually. 
Different combinations of civilization abundance and communication range therefore produce statistically equivalent levels of isolation whenever they yield the same value of \(\eta\). 
The exponential form is expected for a spatial Poisson process, 
in which the number of direct communication partners follows a Poisson distribution with mean degree \(\langle k \rangle = \eta\).
The probability that a civilization possesses no communication links is therefore \(P(k=0)=e^{-\eta}\).
The excellent agreement between simulation and theory confirms that \(\eta\) can be interpreted as the mean number of direct contacts per civilization and provides a natural measure of interstellar contactability in Galactic civilization networks.

The residual scatter visible in Figure~\ref{fig:P0eta} at small $\eta$ is not purely statistical. 
Since $cL/R=(\eta/N)^{1/2}$, small civilization numbers correspond to large communication distances, where the boundary correction of Equation~\eqref{eq:boundary} is largest.
The resulting deficit causes $\eta$ to slightly overestimate the mean degree and therefore predicts an isolation probability somewhat below the measured value.
The departures from $e^{-\eta}$ thus reflect the approximation $\langle k\rangle=\eta$ rather than any failure of the underlying Poisson description. 
In what follows, $\eta$ is retained as the control parameter; the associated error is set by the boundary correction and is only a few per cent for $cL/R\lesssim0.2$, 
decreasing rapidly as $cL/R$ becomes smaller.

\subsubsection{The Contact Threshold}\label{sec:contact}
The obtained relation \(P_0=e^{-\eta}\) provides a simple criterion for identifying the onset of interstellar contact.
When \(\eta=1\), approximately 63\% of civilizations possess at least one communication link, while 37\% remain isolated.
The condition \(\eta \simeq 1\) therefore represents the point at which interstellar contact becomes more common than isolation.
Below this value, most civilizations remain isolated from the rest of the Galactic population. 
Above this value, direct communication with at least one neighbouring civilization becomes the typical situation.
We therefore identify 
\begin{equation}
\eta_{\rm contact} \simeq 1
\label{eq.eta_cont}
\end{equation}
as a characteristic contact threshold for Galactic civilization networks. 
This threshold does not imply the existence of a Galactic-wide communication network. 
Rather, it marks the transition between a regime dominated by isolated civilizations and a regime in which local interstellar contacts become common.

From the perspective of the Fermi paradox, this result suggests that the absence of contact does not necessarily require civilizations to be rare. 
Even in a Galaxy containing many technological civilizations, 
interstellar contact may remain unlikely whenever the expected number of contacts per civilization is substantially smaller than unity.

\subsection{Giant Components and the Network Threshold} \label{sec:network}
\subsubsection{Phase Diagram of the Giant Component Fraction}
The contact threshold identified in Section~\ref{sec:contact} marks the onset of direct interstellar communication. 
However, establishing contact with neighboring civilizations does not necessarily imply the formation of a large-scale Galactic communication network. 
A civilization may establish contact with one or several neighbours while remaining part of a small disconnected cluster.
To investigate the emergence of large-scale connectivity, we next examine the giant component fraction,
\begin{equation}
g = \frac{S_{\max}}{N},
\label{eq.g}
\end{equation}
where \(S_{\max}\) denotes the size of the largest connected component in the network.
The quantity \(g\) serves as the order parameter of network connectivity. 
Values of \(g \ll 1\) indicate that the network consists primarily of small disconnected clusters, 
whereas \(g \sim 1\) implies that a substantial fraction of all civilizations belongs to the same connected network.

\begin{figure}[htbp]
\centering
\includegraphics[width=1.0\linewidth]{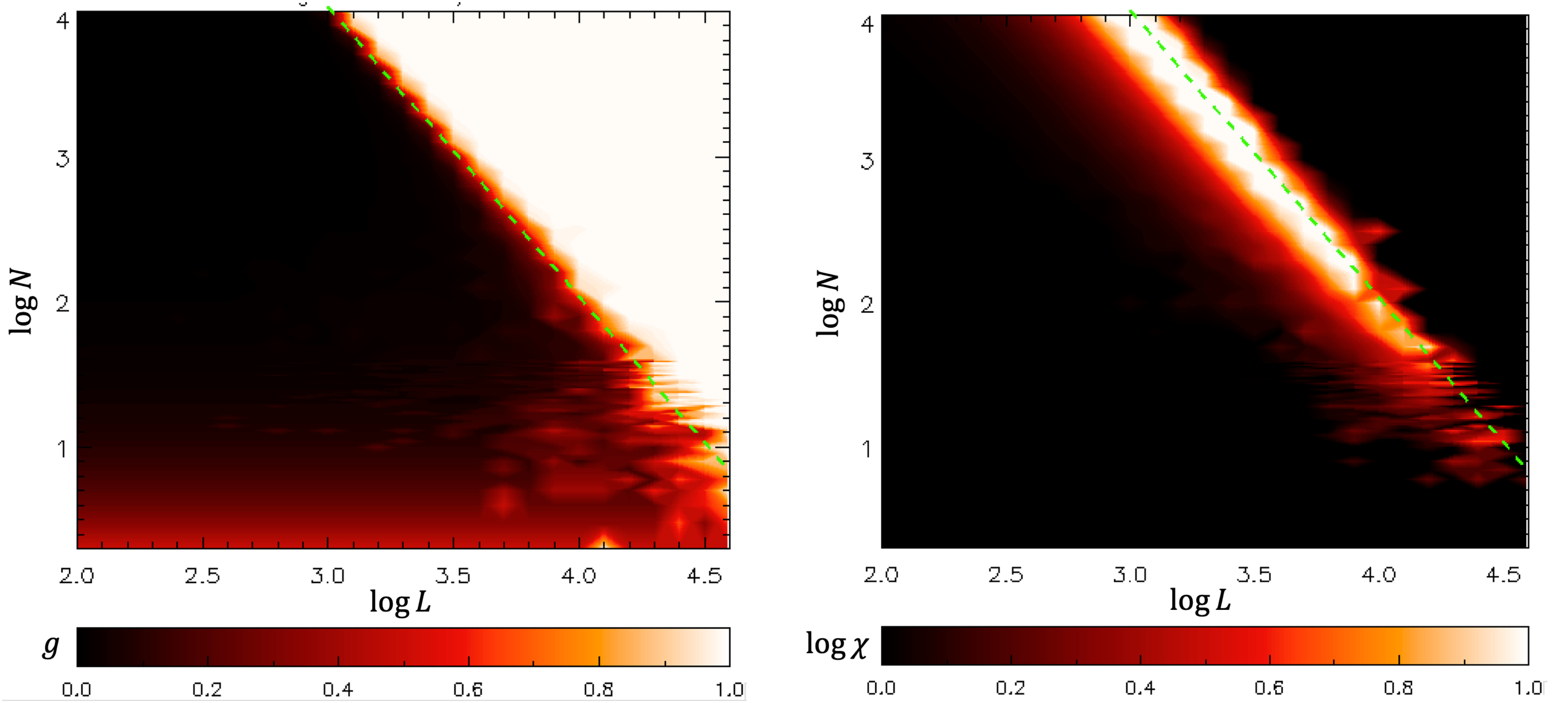}
\caption{
Phase diagrams of Galactic civilization networks in the $(N,L)$ parameter space. 
In both panels, the green dashed line indicates the relation $\eta = \eta_{\rm network} = 4.33$.
Left: Giant component fraction, $g=S_{\max}/N$.
The colour scale represents the fraction of civilizations belonging to the largest connected component. 
A sharp transition is observed between a fragmented regime ($g \simeq 0$) and a highly connected regime ($g \simeq 1$), 
indicating the emergence of a Galactic-scale communication network.
Right: Network susceptibility, $\log \chi$.
The colour scale represents the characteristic size of finite connected components. 
A pronounced ridge of enhanced susceptibility coincides with the transition region seen in the left panel, identifying the percolation transition of the network.
}
\label{fig:gmap}
\end{figure}

Figure~\ref{fig:gmap} (Left) shows $g$ in the (\(N,L\)) parameter space. 
For small civilization numbers and short communicative lifetimes, the largest connected component contains only a small fraction of the total population, 
yielding values of \(g\) close to zero. 
As either \(N\) or \(L\) increases, a sharp transition becomes visible, beyond which the giant component rapidly grows and occupies a large fraction of the network.
The transition boundary appears approximately linear in logarithmic coordinates and is markedly distinct from the contact transition identified in Figure~\ref{fig:P0map}. 
In the intermediate region, isolated civilizations are already uncommon, yet the communication network remains fragmented into multiple disconnected clusters. 
Only at larger values of \(N\) and \(L\) does a Galactic-scale connected component emerge.

These results suggest that interstellar contact and network formation represent two distinct stages of Galactic connectivity. 
The former is associated with the disappearance of isolated civilizations, 
whereas the latter corresponds to the appearance of a giant connected component linking a substantial fraction of the Galactic civilization population.

\subsubsection{Identification of the Percolation Transition} \label{sec: Percolation}
The rapid growth of the giant component shown in the left panel of Figure~\ref{fig:gmap} suggests the presence of a percolation transition.
To determine the transition point more quantitatively, we evaluate the network susceptibility,
\begin{equation}
\chi = \frac{\sum_s s^2 n_s} {\sum_s s n_s},
\end{equation}
where \(n_s\) denotes the number of connected components containing \(s\) civilizations. 
The summation excludes the largest connected component in each realization.
The susceptibility $\chi$ measures the characteristic size of clusters in the network. 
In percolation systems, \(\chi\) exhibits a pronounced maximum near the critical point, where clusters merge to form a giant connected component \citep{StaufferAharony1992,MeesterRoy1996}. 
It therefore provides a sensitive indicator of the percolation transition.

The right panel of Figure~\ref{fig:gmap} presents \(\log \chi\) in the \((N,L)\) parameter space. 
A well-defined ridge of enhanced susceptibility is visible, indicating the locations where the network undergoes the most rapid structural change. 
This ridge closely follows the boundary separating the fragmented and connected regimes identified in the left panel. 
Furthermore, the susceptibility ridge is well described by a constant value of the contactability parameter $\eta$. 
Evaluating \(\eta\) at the susceptibility $\chi$ peaks yields
\begin{equation}
\eta_{\rm network} = 4.33 \pm 0.13.
\label{eq:eta_network}
\end{equation}
The corresponding relation, \(\eta=4.33\), shown as the green dashed lines in Figure~\ref{fig:gmap}, closely follows the observed transition ridge.
This value may be compared with the critical mean degree reported for RGGs and continuum percolation systems, 
for which the percolation transition occurs at $\langle k\rangle\simeq4.5$ \citep{DallChristensen2002,Penrose2003}.

Two systematic effects limit the precision of this comparison, both becoming largest at small civilization numbers.
First, the susceptibility peak is a finite-size estimator whose position approaches the asymptotic threshold only in the infinite system limit \citep{StaufferAharony1992,MeesterRoy1996}. 
Since the relevant size parameter, $R/(cL)$, decreases toward small $N$, the finite-size shift grows in that regime,
and the dense integer sampling for $2 \le N \le 40$ weights the ridge fit towards it.
Second, the boundary correction discussed in Section~\ref{sec.contact} implies that the true mean degree is slightly smaller than $\eta$, 
so that a given critical mean degree corresponds to a larger apparent value of $\eta$.
The uncertainty quoted in Equation~\eqref{eq:eta_network} includes only the scatter of the peak positions and does not account for either systematic effect. 
The measured value should therefore be regarded as consistent with, but likely slightly below, the asymptotic critical mean degree of approximately 4.5.

The peak locations of $\chi$ thus provide a convenient and objective estimator of the percolation threshold throughout the \((N,L)\) parameter space. 
The existence of a nearly universal critical value indicates that the percolation transition is controlled by the single dimensionless quantity \(\eta\).

\subsubsection{Continuity of the Transition}
\begin{figure}[htbp]
\centering
\includegraphics[width=1.0\linewidth]{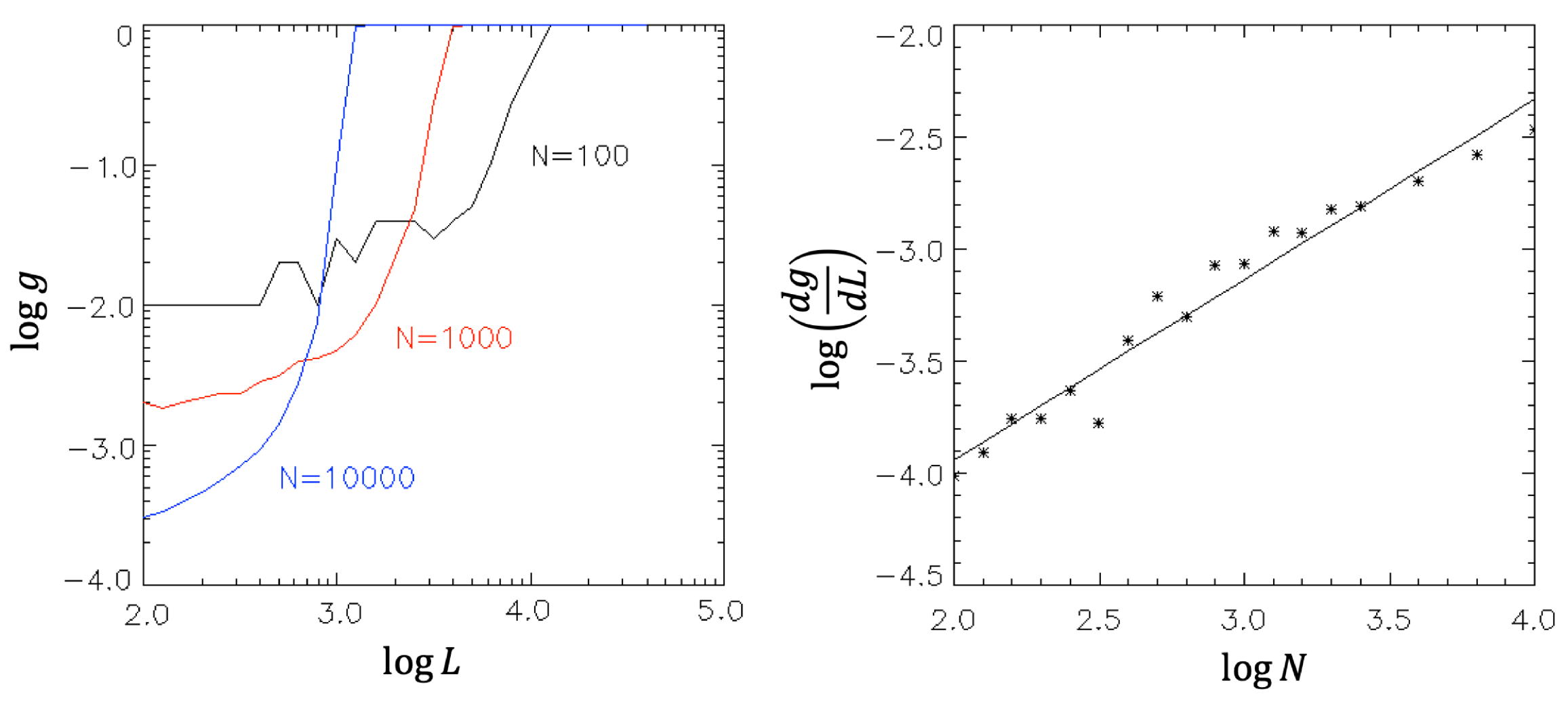}
\caption{
Sharpening of the network transition with civilization number.
Left: Giant component fraction \(g\) as a function of communicative lifetime \(L\) for civilization number \(N=10^2\), \(10^3\), and \(10^4\).
The transition becomes progressively steeper with increasing $N$.
Right: Dependence of the transition slope \(dg/dL\) on civilization number \(N\). 
The solid line shows the best-fitting power-law relation, \(dg/dL\propto N^{0.8}\).
}
\label{fig:fss}
\end{figure}

The universal network threshold identified in the previous section suggests that the emergence of a giant component corresponds to a continuous percolation transition.
To further test this interpretation, the finite-size dependence of $g$ was examined.
The left panel of Figure~\ref{fig:fss} shows the giant component fraction \(g\) as a function of the communicative lifetime \(L\) 
for three representative civilization numbers, \(N=10^2\), \(10^3\), and \(10^4\).
In all cases, the giant component emerges at a characteristic value of \(L\), but the transition becomes progressively steeper as $N$ increases.
This behavior is consistent with a continuous phase transition, for which finite systems exhibit a smooth transition that approaches a sharp critical point in the thermodynamic limit.

To quantify this effect, the transition slope \(dg/dL\) was measured for each value of \(N\).
The slope was determined by fitting the region \(0.05 < g < 0.99\),
which encompasses the rapid growth of the giant component while excluding the asymptotic plateaus at small and large values of \(g\).
The resulting dependence of \(dg/dL\) on civilization number $N$ is shown in the right panel of Figure~\ref{fig:fss}.
A clear power-law relation is observed,
\begin{equation}
\frac{dg}{dL} \propto N^{0.80\pm0.04}.
\end{equation}
Finite-size effects are expected to narrow a continuous percolation transition as system size increases \citep{StaufferAharony1992,MeesterRoy1996}, 
and the observed sharpening with $N$ is consistent with that expectation.
Together with the threshold $\eta_{\rm network}=4.33\pm0.13$, 
the result supports the interpretation of Galactic network formation as a continuous percolation transition governed by the contactability parameter $\eta$.

\subsubsection{The Network Threshold}
The results presented above demonstrate that Galactic civilization networks undergo a qualitative transition when the expected number of contacts per civilization 
reaches a critical value of $ \eta_{\rm network} = 4.33 \pm 0.13$.
At this threshold, a giant connected component emerges and rapidly grows to encompass a substantial fraction of the civilization population.

It is important to distinguish the network threshold from the contact threshold identified in Section~\ref{sec:contact}. 
The contact threshold, \(\eta_{\rm contact}\simeq1\), marks the point at which most civilizations can establish at least one direct communication link.
However, local contacts alone do not imply large-scale connectivity.
In the range $\eta_{\rm contact} < \eta < \eta_{\rm network}$, civilizations typically possess communication partners but remain distributed among numerous disconnected clusters.
Only when $\eta > \eta_{\rm network}$ does a Galactic-scale communication network emerge. 
Above this threshold, a large fraction of civilizations becomes connected through chains of intermediate civilizations, 
allowing information to propagate across distances much greater than the communication range of any individual civilization.

The existence of these two thresholds demonstrates that interstellar contact and network formation are distinct processes.
While direct communication becomes common near \(\eta_{\rm contact}\simeq1\), 
the emergence of a Galaxy-wide communication network requires a substantially higher level of connectivity,  \(\eta_{\rm network}\simeq4.33\). 
This distinction naturally separates Galactic civilization networks into the Isolation Phase, Contact Phase, and Network Phase discussed in the following section.

%%% Section 4 %%%%%%%%%%%%%

\section{Discussion}
\subsection{Contactability as the Governing Parameter}
A central result of this study is that the large-scale properties of Galactic civilization networks can be described by a single dimensionless quantity, $\eta = N(cL/R)^2$, 
which represents the expected number of direct communication partners per civilization.
At first sight, interstellar contact appears to depend on two independent factors: the abundance of civilizations (\(N\)) and their communication range (\(cL\)). 
The results presented in Section~\ref{sec:result}, however, show that these quantities are not the most fundamental variables governing network behavior. 
Instead, civilizations with different values of \(N\) and \(L\) exhibit remarkably similar connectivity properties whenever they share the same value of \(\eta\).
This finding suggests that the prospects for interstellar contact are governed not by civilization abundance alone, but by their collective contactability. 
A large number of civilizations does not guarantee connectivity, 
whereas sufficiently long communication ranges can enable substantial network formation even for relatively small populations.
The contactability parameter $\eta$ therefore provides a natural complement to the Drake equation by characterizing communication connectivity rather than civilization abundance.

\subsection{Relation to Random Geometric Graphs and Continuum Percolation}
The theoretical basis of GCNT lies in its close correspondence with RGGs and continuum percolation. 
In the present model, civilizations are distributed randomly within a two-dimensional Galactic disk, 
and communication links are established whenever the separation between two civilizations is smaller than a characteristic communication distance \(cL\). 
This construction is mathematically equivalent to a RGG, in which nodes are embedded in space and connected according to a distance criterion \citep{Penrose2003,DallChristensen2002}.
Within this framework, the contactability parameter $\eta = N(cL/R)^2$ has a simple graph-theoretical interpretation. 
Using the civilization surface density, $n = N/(\pi R^2)$, the contactability parameter can be rewritten as 
\begin{equation} \label{eq:rho}
\eta = \pi n (cL)^2, 
\end{equation}
which corresponds to the expected number of nodes within a communication radius \(cL\). 
Thus, \(\eta\) corresponds to the mean degree of the corresponding RGG in the limit $cL/R\to0$.

This interpretation naturally explains several key results obtained in Section~\ref{sec:result}. 
First, the isolation probability follows $P_0 = e^{-\eta}$ as expected for a Poisson distribution of node degrees. 
Second, the network threshold, $\eta_{\rm network} = 4.33 \pm 0.13$, is consistent with, although systematically below, the critical mean degree of approximately 4.5 
reported for two-dimensional RGGs and continuum percolation systems \citep{DallChristensen2002,Penrose2003}, as discussed in Section~\ref{sec: Percolation}.
Third, the transition sharpens as a power of $N$, as expected for a continuous percolation transition \citep{StaufferAharony1992,MeesterRoy1996}. 
Taken together, these correspondences indicate that the connectivity properties of Galactic civilization networks are not unique to SETI,
but are manifestations of the same geometric principles governing spatial communication networks in general. 
GCNT may therefore be viewed as an application of RGG theory and continuum percolation to the problem of interstellar communication.

\subsection{Three Phases of Galactic Civilization Networks}
\begin{figure}[htb]
\centering
\includegraphics[width=0.7\linewidth]{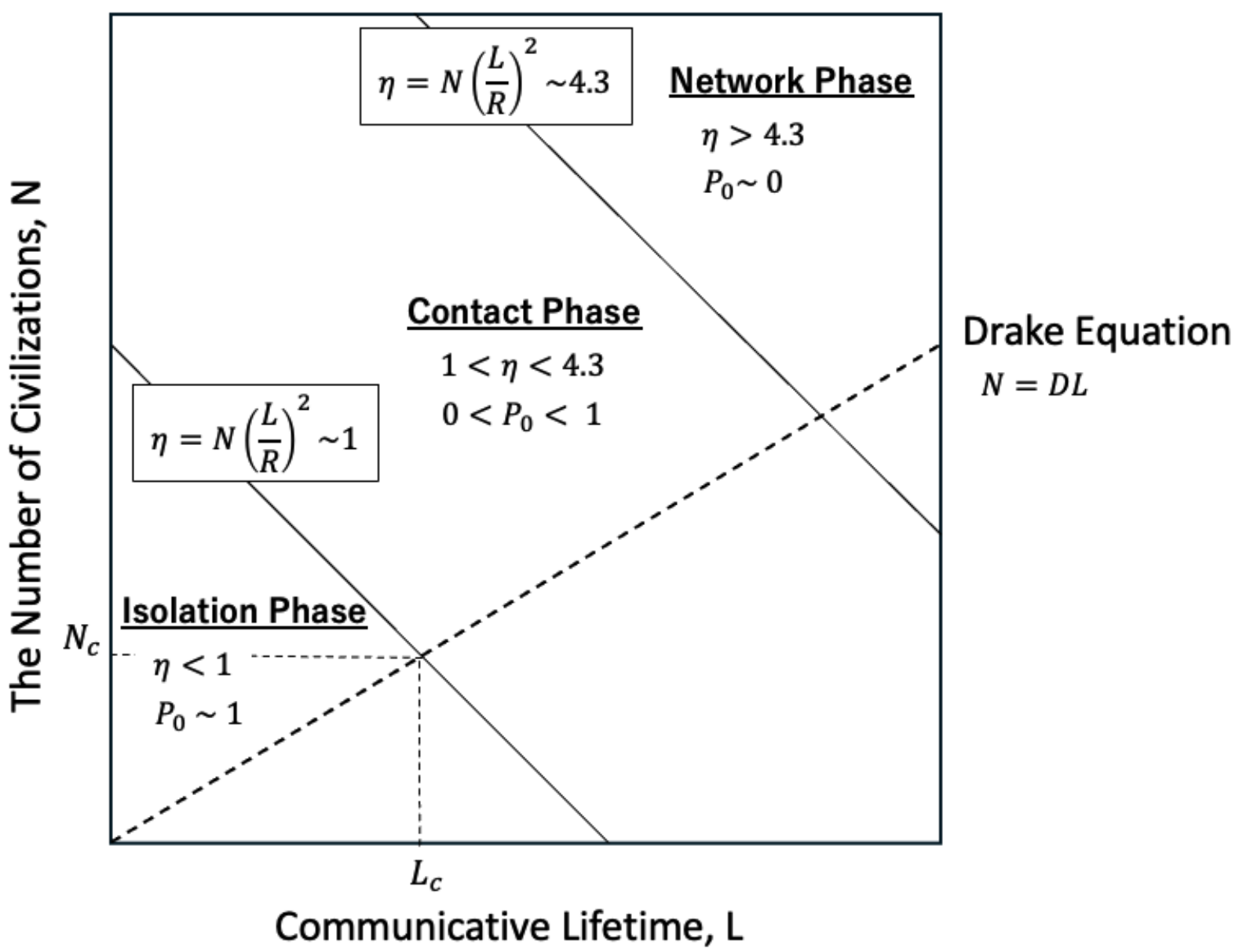}
\caption{
Schematic phase diagram of Galactic civilization networks in the $(L,N)$ parameter space. 
The solid lines correspond to the contact threshold, $\eta=N(cL/R)^2\simeq1$, and the network threshold, $\eta=N(cL/R)^2\simeq4.3$,
which divide the parameter space into three connectivity regimes: the Isolation Phase, Contact Phase, and Network Phase.
In the Isolation Phase ($\eta<1$), most civilizations remain isolated ($P_0\sim1$). 
In the Contact Phase ($1<\eta<4.3$), interstellar contact becomes common, but the network remains fragmented into disconnected clusters ($0<P_0<1$). 
In the Network Phase ($\eta>4.3$), a giant connected component emerges and Galactic-scale communication becomes possible ($P_0\sim0$).
The dashed line represents the Drake relation, $N=DL$, for a fixed Drake parameter $D$. 
Its intersections with the contact threshold define the characteristic values $(L_c,N_c)$ required for the onset of interstellar contact.
}
\label{fig:three_phases}
\end{figure}

The existence of two characteristic thresholds, \(\eta_{\rm contact}\simeq 1\) and \(\eta_{\rm network}\simeq 4.33\),
naturally divides Galactic civilization networks into three distinct connectivity regimes. 
These regimes are illustrated schematically in Figure~\ref{fig:three_phases} and correspond to qualitatively different conditions for interstellar communication.

The first regime is the \textit{Isolation Phase}, $\eta < \eta_{\rm contact}$.
In this regime, most civilizations remain disconnected because the typical separation between neighbors exceeds the communication range, 
making direct interstellar communication rare or absent.
The second regime is the \textit{Contact Phase}, $\eta_{\rm contact} < \eta < \eta_{\rm network}$.
In this regime, most civilizations possess at least one communication partner, but the network remains fragmented into disconnected clusters. 
Information can circulate locally, yet no Galactic-scale communication network exists.
The third regime is the \textit{Network Phase}, $\eta > \eta_{\rm network}$.
In this regime, a giant connected component contains a substantial fraction of all civilizations, 
allowing information to propagate across Galactic scales through intermediate civilizations even when direct communication is impossible.

This three-phase picture highlights the distinction between contact and connectivity. 
While local communication becomes common in the Contact Phase, a Galactic-scale communication network emerges only in the Network Phase. 
Thus, the contactability parameter $\eta$ serves as a control parameter governing the large-scale organization of Galactic civilization networks.

\subsection{Implications for the Fermi Paradox}
The Fermi paradox is traditionally formulated as a discrepancy between the apparent likelihood of extraterrestrial civilizations and the lack of observational evidence for their existence. 
In its simplest form, the paradox asks: if technological civilizations are common in the Galaxy, why has no confirmed interstellar contact occurred?
Most discussions of the paradox have focused on the abundance of civilizations, as represented by the Drake equation. 
In this view, the absence of contact is often interpreted as evidence that the number of communicative civilizations, \(N\), must be extremely small.
However, the results of the present study suggest that civilization abundance alone is insufficient to determine the probability of interstellar contact.

The contactability parameter, $\eta = N(cL/R)^2$, introduces a distinction between the existence of civilizations and their ability to establish communication links. 
Even when \(N \gg 1\), civilizations may remain effectively isolated if their communication ranges are too small, or if they are distributed too sparsely throughout the Galaxy. 
In such cases, the network remains in the Isolation Phase (\(\eta<1\)), and the probability of contact is low despite the presence of multiple civilizations.
This result suggests that the absence of confirmed extraterrestrial contact does not necessarily imply that humanity is alone in the Galaxy. 
Rather, it may indicate that Galactic civilization networks have not yet exceeded the contact threshold. 
From this perspective, the Fermi paradox can be viewed not only as a problem of abundance, but also as a problem of connectivity.

The present framework offers a possible interpretation of the Fermi paradox rather than a resolution of it. 
If the Galaxy lies below the contact threshold ($\eta<1$), humanity may occupy the Isolation Phase of a Galactic civilization network (Section~\ref{sec:obs}).
Whether this is the case remains unknown, since current observations constrain $\eta$ only weakly and the model relies on the assumptions discussed in Section~\ref{sec:limit}.

\subsection{Extension of the Drake Framework}\label{sec:extension}
The Drake equation (Equation~\ref{eq:drake}) provides a widely used framework for estimating the number of communicative civilizations in the Galaxy. 
Following \citet{Prantzos2020}, Equation (\ref{eq:drake}) can be written in the compact form
\begin{equation}
N = DL,
\end{equation}
where
\begin{equation}
D = R_{\rm ASTRO} \cdot f_{\rm BIOTEC} = R_\star \cdot f_{p} \cdot n_{e} \cdot f_{l} \cdot f_{i} \cdot f_{c}
\end{equation}
is the Drake parameter, which combines all Drake-equation factors associated with the emergence of communicative civilizations.
While the Drake equation predicts civilization abundance, it does not directly address whether those civilizations are capable of establishing interstellar communication.
The present study extends this framework by introducing the contactability parameter, $\eta = N(cL/R)^2$,
which characterizes the expected number of communication partners per civilization.
Substituting the Drake equation into the definition of \(\eta\) yields
\begin{equation}
\eta = \frac{D c^2}{R^2}L^3.
\end{equation}

The importance of civilization lifetime for interstellar communication has long been recognized \citep{vonHoerner1961}. 
It has also played a central role in anthropic analyses of the future prospects of technological civilizations \citep{Gott1993}. 
More recently, \citet{Rahvar2026} argued that, under optimistic assumptions regarding the emergence of intelligent life, 
the absence of confirmed extraterrestrial contact implies an upper limit of order $L \lesssim 5\times10^{3}\ {\rm yr}$. 
Their analysis reinforced the central role of civilization lifetime in SETI and in interpretations of the Fermi paradox. 
However, such studies focus on abundance and detectability rather than on Galactic communication connectivity.
The present framework extends this idea by showing that, whereas the Drake equation predicts that the number of civilizations increases linearly with lifetime (\(N\propto L\)), 
the contactability parameter scales as $ \eta \propto L^3$.
This cubic dependence provides a quantitative explanation for the long-recognized importance of civilization lifetime in determining the prospects for interstellar communication.
This result assumes that the communication range is the light horizon $cL$, so that range and lifetime are proportional. 
If range is instead set independently of $L$, $\eta$ grows only linearly with $L$. 
Paper~III treats the detection range and light horizon as separate quantities and explores the consequences.

The existence of the contact threshold further allows the Drake framework to be translated into conditions for communication connectivity. 
Using the contact threshold, $\eta_{\rm contact}\simeq1$, the minimum lifetime required for interstellar contact ($L_c$) is
\begin{equation}
L_c = \left(\frac{R^2}{D c^2}\right)^{\frac{1}{3}}.
\end{equation}
The corresponding number of civilizations ($N_c$) is
\begin{equation}
N_c = DL_c = \left(\frac{DR}{c}\right)^{\frac{2}{3}}.
\end{equation}
Using the optimistic estimate $f_{\rm BIOTEC} \sim 0.15$ \citep{Tsumura2020} together with  $R_{\rm ASTRO} \sim 0.1\ {\rm yr^{-1}}$ \citep{Prantzos2020}
discussed in Section~\ref{sec:Drake}, one obtains $D \sim 0.015\ {\rm yr^{-1}}$,
corresponding to approximately one new communicative civilization every 70 years in the Galaxy.
The contact threshold therefore implies $L_c \sim 5.5\times10^3\ {\rm yr}$, and $N_c \sim 83$.
In other words, interstellar contact becomes likely only if communicative civilizations typically survive for several thousand years and if several tens of civilizations coexist within the Galaxy.
Interestingly, the characteristic lifetime implied by the contact threshold is comparable to the upper limit of order $5\times10^{3}$ yr inferred independently by \citet{Rahvar2026}. 
The two estimates are derived from different considerations: Galactic connectivity in the present work and the Fermi paradox in theirs.
Representative values of \(L_c\) and \(N_c\) for several assumed Drake parameters are listed in Table~\ref{tab:critical_drake}.

These relations illustrate how the present network framework extends the traditional Drake equation. 
Rather than predicting only the number of civilizations, it provides a means of determining whether those civilizations are likely to remain isolated, 
establish local contact, or become integrated into a Galaxy-wide communication network.
Consequently, the contactability parameter \(\eta\) may be regarded as a natural complement to the Drake equation, 
linking civilization abundance to communication connectivity.

\begin{table}
\centering
\caption{Critical civilization lifetime ($L_c$) and abundance ($N_c$) required for the onset of interstellar contact ($\eta_{\rm contact}=1$) 
for representative values of the Drake parameter ($D$).
For the smallest Drake parameter listed, the critical values correspond to $cL_{c}/R\simeq0.6$ and $N_{c}\simeq3$; 
in this regime the boundary correction of Section~\ref{sec.contact} reaches approximately $25\%$ and the number of civilizations is too small for a statistical description to be meaningful. 
This row is included only to indicate the trend.
}
\label{tab:critical_drake}
\begin{tabular}{ccc}
\hline
$D\ ({\rm yr}^{-1})$ & $L_c\ ({\rm yr})$ & $N_c$ \\
\hline
$10^{-2}$ & $6.30\times10^3$ & $63.0$ \\
$10^{-3}$ & $1.36\times10^4$ & $13.6$ \\
$10^{-4}$ & $2.92\times10^4$ & $2.92$ \\
\hline
\end{tabular}
\end{table}

\subsection{SETI Implications of the Contact Threshold}
Writing the civilization density as
\begin{equation} 
n = \zeta \Sigma_{\star}, 
\end{equation} 
where $\Sigma_\star$ is the stellar surface density and $\zeta$ the fraction of stars hosting communicating civilizations, Equation~(\ref{eq:rho}) becomes
\begin{equation} \label{eq:rhos}
\eta = \pi  \zeta \Sigma_{\star} (cL)^2. 
\end{equation} 
The contact threshold therefore implies
\begin{equation} 
\zeta_{\rm contact} = \frac{1}{\pi \Sigma_{\star} (cL)^2}. 
\end{equation} 
Adopting the local stellar surface density $\Sigma_{\star} \simeq 80\,{\rm pc^{-2}} (\simeq 8\,{\rm ly^{-2}})$ based on the stellar inventory of \citet{Bovy2017} 
and the characteristic lifetime $L_c\simeq5500\,{\rm yr}$, 
we obtain $\zeta_{\rm contact} \simeq 1.4\times10^{-9}$, or approximately one communicating civilization per $7\times10^8$ stars.

The same threshold may be expressed in Drake-equation form through
\begin{equation} \label{eq:zetabiotec} 
\zeta = \frac{N}{N_\star} = f_p\,n_e\,f_{\rm BIOTEC}\, \frac{L}{T_G}, 
\end{equation} 
where $N_\star \simeq R_\star \cdot T_G$ is the total number of Galactic stars and $T_G$ the Galactic age, which yields
\begin{equation} 
f_p\,n_e\,f_{\rm BIOTEC} \gtrsim \frac{T_G} {\pi \Sigma_{\star} c^2 L^3}. 
\end{equation} 
This relation provides a complementary Drake-like criterion for the onset of interstellar contact. 
For $\Sigma_{\star}\simeq8\,{\rm ly^{-2}}$, $L=5500\,{\rm yr}$, and $T_G=10^{10}\,{\rm yr}$, $f_p n_e f_{\rm BIOTEC} \gtrsim 2.5\times10^{-3}$. 
The corresponding constraint on $f_{\rm BIOTEC}$ depends on the poorly known product $f_p n_e$. 
Using the illustrative values $f_p=0.1$ and $n_e=0.2$ adopted by \citet{Prantzos2020} gives $f_{\rm BIOTEC} \gtrsim 0.125$. 
Current occurrence-rate estimates span roughly $f_p n_e \sim 0.004$--$0.5$ \citep{Hsu2019,Bryson2021}. 
The lower end corresponds to conservative occurrence rates for Earth-sized planets when only Sun-like stars are counted, 
while the upper end is obtained when broader habitable-zone definitions \citep{Kopparapu2013} and a wider range of stellar hosts are included,
notably M dwarfs, which dominate the Galactic stellar population \citep{Dressing2015} but whose habitability remains debated \citep{Shields2016}.
This corresponds to $f_{\rm BIOTEC} \gtrsim 5\times10^{-3} - 6\times10^{-1}$. 
Although the numerical value remains uncertain, 
the contact threshold can be reached even if only a modest fraction of potentially habitable planets ultimately develop communicating civilizations.

The large difference between $\zeta_{\rm contact}$ and $f_p n_e f_{\rm BIOTEC}$ arises from the duty-cycle factor $L/T_G$. 
For $L=5500\,{\rm yr}$ and $T_G=10^{10}\,{\rm yr}$, $L/T_G = 5.5\times10^{-7}$. 
Thus even if communicating civilizations arise on a non-negligible fraction of habitable planets, only a tiny fraction are expected to exist simultaneously. 
This is another expression of the strong $\eta\propto L^3$ dependence derived in the GCNT framework.

\subsection{Observational Implications}\label{sec:obs}
The contact and network thresholds identified above allow SETI observations to be translated into quantitative constraints on Galactic civilization networks.
Consequently, the absence of confirmed contact does not necessarily imply that humanity is alone; 
it may simply indicate that Galactic connectivity remains insufficient to support widespread interstellar communication.
Moreover, as discussed in the previous section, even optimistic values of the Drake parameter imply a critical communicative lifetime of approximately $L_c \sim 5.5\times10^3$ yr 
for the onset of interstellar contact. 
Compared with this timescale, humanity has been in a communicative technological phase for only about a century. 
The lack of confirmed extraterrestrial contact over such a short interval is therefore not unexpected, 
even under relatively optimistic assumptions regarding the abundance of Galactic civilizations.

The same relation also places current SETI observations within the framework. 
Since the isolation probability is approximately $P_0\simeq e^{-\eta}$, a non-detection remains consistent at the 5\% level provided $\eta \le -\ln(0.05) = \ln 20 \simeq 3$,
the same value obtained from a Bayesian upper limit with a flat prior.
This bound assumes that every civilization within the communication distance $cL$ would have been detected. 
More generally, a survey complete only to distance $r_s$ constrains
\begin{equation}
N_{s} = \eta \left( \frac{r_{s}}{cL} \right)^{2}
      = \frac{D L r_{s}^{2}}{R^{2}}
\label{eq:survey}
\end{equation}
for $r_s\ll R$. The quantity constrained by a null result is therefore $N_s$, not $\eta$, and the limit $\eta\le\ln20$ is recovered only when $r_s=cL$.
Because $N_s$ depends linearly on $L$ whereas $\eta\propto L^3$, a survey substantially shallower than $cL$ provides only a weak constraint on contactability. 
Current radio SETI surveys are not complete to the critical depth $r_s^\ast = (\ln20\,cR/D)^{1/2} \simeq 3\times10^3~{\rm ly}$ \citep{Wright2018}, 
and therefore do not yet impose a strong observational limit on $\eta$.
The contact threshold $\eta\simeq1$ should consequently be regarded as a physically meaningful reference point rather than an observational upper bound. 
The limit $\eta\le\ln20\simeq3$, adopted as a reference bound in the subsequent papers of this series, corresponds to the idealized case of a survey complete out to $r_s=cL$.

Equation~(\ref{eq:survey}) also shows what such a survey would require. 
Setting $N_s=\ln20$ at $r_s=cL$ gives $L \lesssim 7.9\times10^3~{\rm yr}$, only about 1.4 times larger than the critical lifetime $L_{\rm c}\simeq5.5\times10^3~{\rm yr}$. 
A survey complete to a depth of order $10^4$~ly with no detections would therefore place the Galaxy close to, or below, the contact threshold.
Whether such completeness can be achieved, and whether $r_s=cL$ is physically justified, lies beyond the scope of this paper. 
Paper~III relaxes that identification by treating the detectable range and the communicative lifetime as distinct quantities.

A future first-contact event would immediately provide a quantitative constraint on the contactability parameter.
The detection of even a single extraterrestrial civilization would imply that the Galactic civilization network has crossed the contact threshold, $\eta \gtrsim 1$.
Combining this condition with the Drake relation, $N = DL$, yields lower bounds on both the mean communicative lifetime, $L > L_c$, 
and the number of coexisting civilizations, $N > N_c$.
From a Bayesian perspective, first contact would also provide valuable information beyond these simple inequalities.
Prior to detection, a broad range of values for the Drake parameter $D$, the communicative lifetime $L$, and the civilization abundance $N$ may be considered plausible.
The occurrence of first contact would constitute new observational evidence that favors regions of parameter space yielding $\eta \gtrsim 1$ 
and disfavors models predicting predominantly isolated civilizations.
In this sense, the discovery of an extraterrestrial civilization would not merely reveal the existence of another civilization, 
but would also update our statistical expectations regarding the Galactic civilization population as a whole.

The present framework therefore converts qualitative SETI outcomes into quantitative constraints on Galactic civilization networks. 
In principle, the absence of contact and the occurrence of first contact correspond, respectively, 
to the Isolation Phase and Contact Phase identified in Figure~\ref{fig:three_phases}. 
Future SETI observations may thus provide the first empirical constraints on the connectivity state of the Galactic civilization network.

\subsection{Limitations and Extensions}\label{sec:limit}
The present study represents the simplest realization of GCNT, assuming a uniform, coeval population distributed in a two-dimensional Galactic disk.
Three limitations follow. 
First, civilization density is treated as spatially homogeneous, whereas real Galactic habitability is expected to vary with environment. 
Second, the network is static and therefore neglects the birth, evolution, and extinction of civilizations. 
Third, all civilizations share the same communicative lifetime $L$ and, through the identification of the communication distance with $cL$, the same communication range.

These limitations motivate the subsequent papers of the series. 
Paper~II \citep{GCNT2} introduces Galactic structure and Galactic Habitable Zone models. 
Paper~III \citep{GCNT3} introduces spacetime causality, separates the detection range from the light horizon, and distinguishes listening, audibility, mutual listening, and relay networks. 
Paper~IV \citep{GCNT4} replaces the single lifetime and range by a joint distribution of lifetimes and communication ranges.

Despite its simplicity, the present paper establishes the concepts of contactability and connectivity that underlie all subsequent extensions. 
The connection with random geometric graphs and continuum percolation suggests that these concepts should remain useful in more realistic Galactic models.

%%% Section 5 %%%%%%%%%%%%%

\section{Conclusions}
We investigated the statistical conditions required for interstellar contact by modeling Galactic civilizations as a random geometric communication network. 
Monte Carlo simulations revealed that the large-scale properties of such networks are governed by a single dimensionless parameter, $\eta = N(cL/R)^2$,
which characterizes the expected number of communication partners per civilization.

Two characteristic thresholds were identified: a contact threshold at \(\eta_{\rm contact}\simeq1\), marking the onset of interstellar contact, 
and a network threshold at \(\eta_{\rm network}\simeq4.33\), marking the emergence of a giant connected component. 
Together, these thresholds define the phase diagram shown in Figure~\ref{fig:three_phases}, which separates Galactic civilization networks into the Isolation, Contact, and Network Phases.
By combining this result with the Drake equation, we further showed that, when the communication distance is identified with the light horizon $cL$, contactability scales as $\eta \propto L^3$,
providing a quantitative explanation for the critical role of civilization lifetime in determining the prospects for interstellar communication.

The present study suggests that the fundamental question for SETI is not only how many civilizations exist in the Galaxy, but also how well connected they are. 
Contactability and connectivity may therefore be as important as abundance in determining the structure of Galactic civilization networks.
GCNT provides a framework for linking the abundance of civilizations to the emergence of large-scale communication structure in the Galaxy.
GCNT extends the Drake equation from abundance to connectivity, 
providing a quantitative framework for determining whether Galactic civilizations can contact one another and form large-scale communication networks.

\section*{Declaration of generative AI and AI-assisted technologies in the writing process}
The author used Microsoft 365 Copilot (Microsoft Corporation), a large language model based on GPT technology, to assist with the development of the manuscript, 
including the drafting and revision of text, improvement of English expression, refinement of argument structure, and preparation of figure concepts. 
The author also used Claude (Anthropic), a large language model, to obtain a critical review of the manuscript, to perform independent numerical checks of the results, 
and to assist with the drafting of the corresponding revised passages.
All content generated with AI assistance was critically reviewed, edited, and verified by the author. 
The author assumes full responsibility for the content of the manuscript, including its analyses, interpretations, and conclusions.

\section*{Declaration of competing interest}
The author declares that he has no known competing financial interests or personal relationships
that could have appeared to influence the work reported in this paper.

\section*{Data availability}
The code and data supporting this study are available from the author upon reasonable request.

%%       \cite{<label>} ==> [1]

%%
%Example citation, See \cite{lamport94}.

\bibliographystyle{elsarticle-num-names} 
\bibliography{Tsumura_GCNT1}

\end{document}